\documentclass[11pt]{article}

\usepackage[margin=1in]{geometry}
\usepackage[T1]{fontenc}
\usepackage[utf8]{inputenc}
\usepackage{lmodern}
\usepackage{amsmath,amssymb}
\usepackage{booktabs}
\usepackage{array}
\usepackage{graphicx}
\usepackage{hyperref}
\usepackage{xurl}
\usepackage{setspace}
\usepackage{enumitem}
\usepackage{authblk}
\usepackage{natbib}

\hypersetup{
  colorlinks=true,
  linkcolor=blue,
  urlcolor=blue,
  citecolor=blue
}

\newcommand{\pos}{\textsf{Positive}}
\newcommand{\neu}{\textsf{Neutral}}
\newcommand{\nega}{\textsf{Negative}}

\title{FinBERT-FOMC-Aspects:\\
An Aspect-Conditioned Sentiment Model for the Central Bank's\\
Growth--Employment--Inflation Dilemma}

\author{Wonseong Kim\thanks{Corresponding author: \texttt{kimwonseong@iiasa.ac.at}}}

\affil{International Institute for Applied Systems Analysis}

\date{}

\begin{document}
\maketitle
\onehalfspacing

\begin{abstract}
\noindent
Sentiment models applied to FOMC minutes return one polarity per sentence, yet the same
sentence can carry opposite signals for growth, employment, and inflation. Because FOMC
language about real activity dominates, single-output models align mainly with growth and
say little about the inflation side of the dual mandate. The measurement problem is
therefore target specification, not model accuracy alone. We aim to make the policy
target of each sentiment score explicit and measurable. To that end, we reformulate the
task as aspect-conditioned classification: a single fine-tuned FinBERT model receives an
aspect name and a sentence as a text pair and returns the sentiment of that sentence
\emph{with respect to that aspect}. The model is trained on a workbook of 10{,}500
sentence rows (9{,}581 unique FOMC sentences) labeled separately for growth,
employment, and inflation, with label provenance (1{,}405 rows human-labeled;
9{,}095 rows LLM zero-shot) fully disclosed. On a sentence-grouped
holdout set with a leakage guard, the model reaches 0.879 accuracy and 0.798 macro F1
across the three aspects. Applied to 2025--2026 FOMC minutes, the aspect-conditioned
scores separate real-activity optimism from inflation concern and isolate the dilemma
sentences on which a single aggregate label is least interpretable. The inflation aspect
index tracks the Cleveland Fed inflation-expectations measure more closely than three
widely used aggregate sentiment models. We release the model, the training workbook, the
split manifest, and the full evaluation artifacts for public use.
\end{abstract}

\vspace{0.5em}

\section{Introduction}

Consider a sentence from FOMC minutes that describes strong labor market gains alongside
elevated price pressures. For a growth-focused reader the sentence is good news. For a
price-stability-focused reader it signals a tightening dilemma. A single positive,
neutral, or negative label cannot carry both readings at once.

Dictionary methods \citep{loughran2011,hutto2014}, financial language models
\citep{araci2019,devlin2019}, and FOMC-specific fine-tuning
\citep{gossi2023,kim2023analyzing,shah2023,kim2024small} extract directional signals
from central bank communication, and domain-specific fine-tuning improves label accuracy
over off-the-shelf models \citep{kim2024small}. Yet the label target usually remains
underspecified: these models return one polarity per sentence without saying which
policy objective that polarity evaluates. \citet{wang2021} argued that FOMC economic
projection language should be evaluated aspect by aspect. We take that argument to
general FOMC minutes and treat it as a measurement problem.

The problem is structural rather than incidental. In our human-labeled data, a majority
of sentences receive different labels across growth, employment, and inflation, and the
three aspect labels correlate only weakly with one another
(Section~\ref{sec:data}). One sentence-level label cannot represent three distinct
policy judgments, and whichever aspect dominates the training corpus of an aggregate
model is the aspect that model silently measures.

We therefore reformulate the task as \emph{aspect-conditioned} sentiment classification.
A single BERT-based classifier receives the aspect name and the sentence as a text pair
and scores the sentence separately for growth, employment, and inflation
(Section~\ref{sec:method}). The model, released as
\texttt{Wonseong/FinBERT-FOMC-aspects} \citep{hfmodel2026}, is fine-tuned from
FinBERT-FOMC \citep{gossi2023} on a workbook of 10{,}500 sentence rows (9{,}581
unique FOMC sentences) with three aspect labels each. We disclose label provenance in
full: 1{,}405 rows carry human labels
from the framework of \citet{kim2024small}, and the remaining 9{,}095 carry zero-shot
labels from an open-weight LLM, generated with a prompt derived from the same human
labeling guidelines.

Three contributions follow. First, we provide an explicit formulation and a trained,
publicly available model for aspect-conditioned sentiment measurement of FOMC text, with
a leakage-guarded evaluation design in which no sentence appears in both the training
and holdout splits. Second, we report transparent, disaggregated evaluation results,
per aspect and per class with confusion matrices, rather than a single headline
number, and we show where the task remains hard (minority classes under heavy
neutral-label imbalance). Third, we demonstrate the economic payoff: on 2025--2026 FOMC
minutes the aspect-conditioned scores separate real-activity optimism from inflation
concern, isolate real-activity-versus-inflation dilemma sentences, and track the
Cleveland Fed inflation-expectations measure more closely than three aggregate
sentiment models.

\section{Related Work}\label{sec:related}

Early work on financial and central bank text relied on field-specific dictionaries
\citep{loughran2011} and rule-based scorers such as VADER \citep{hutto2014}.
Pre-trained transformers \citep{devlin2019} changed the toolkit, and the name
``FinBERT'' now covers at least three distinct models that are often conflated.
\citet{araci2019} fine-tuned BERT on the Financial PhraseBank for sentence-level
financial sentiment; this is the model distributed as FinBERT-Prosus and used as a
baseline below. \citet{yang2020finbert} and \citet{huang2023finbert} pre-trained BERT
from financial communications corpora (analyst reports, earnings calls, 10-Ks) and
showed gains on financial NLP tasks including sentiment. \citet{liu2020finbert}
pre-trained a financial BERT with multi-task self-supervision for financial text
mining. We are explicit about this lineage because our base model inherits from only
one branch: FinBERT-FOMC \citep{gossi2023} fine-tuned the financial-sentiment FinBERT
on FOMC-specific sentences with a sentiment-focus relabeling method, reporting higher
accuracy on FOMC language than its general-finance parent.

For Federal Reserve communication specifically, \citet{kim2023analyzing} evaluated
language models on FOMC minutes and documented accuracy constraints on this text type;
\citet{shah2023} released an FOMC-statement dataset with a hawkish--dovish
classification task and market analysis; and \citet{kim2024small} benchmarked
Llama-3-70B, GPT-4, FinBERT-FOMC, FinBERT, and VADER on central bank sentences, finding
that small domain fine-tuned models remain competitive with much larger generative
models. All of these assign one label per sentence.

A separate line of work decomposes central bank communication by topic or target.
\citet{wang2021} applied aspect-based sentiment analysis to FOMC economic projections,
scoring growth, employment, and inflation separately. Aspect-based sentiment analysis
itself is a mature NLP task \citep{pontiki2014}, typically solved either with separate
per-aspect classifiers or with a single model conditioned on the aspect through the
input. We adopt the conditioned-input design because it shares parameters across
aspects, allows one deployment artifact instead of three, and makes adding aspects a
data problem rather than an architecture change.

Our contribution relative to this literature is to connect the two lines: we show that
the aggregate-sentiment models commonly applied to FOMC minutes behave like growth
models, and we provide a single released model that makes the aspect explicit at
inference time.

\section{Data}\label{sec:data}

\subsection{Corpus and labels}

The training workbook contains 10{,}500 sentence rows drawn from FOMC minutes,
covering 9{,}581 unique sentences; 1{,}032 rows are flagged as oversampled duplicates
created by sampling with replacement, and the remaining duplicates are repeated
human-labeled rows. Each
sentence carries three labels, one each for growth, employment, and inflation,
on a three-class scale: \nega{} (0), \neu{} (1), \pos{} (2). The label answers the
question: \emph{what does this sentence signal about the outlook for this aspect?} A
sentence reporting rising payrolls is \pos{} for employment; a sentence reporting
elevated price pressures is \pos{} for inflation in the directional sense (inflation
moving up), which a policy reader may well regard as adverse news. Keeping direction
and desirability separate is deliberate: direction is what the text states, while
desirability depends on the mandate side that the reader cares about. Stacking the three
aspect labels yields $10{,}500 \times 3 = 31{,}500$ training rows.

\subsection{Label provenance}

We disclose provenance at the row level. Of the 10{,}500 rows, 1{,}405 carry
human labels produced under the annotation framework of \citet{kim2024small}. The
remaining 9{,}095 rows carry zero-shot labels generated by an open-weight large
language model (\texttt{oss-20b}), using a prompt derived from the same human
annotation guidelines; the prompt text ships with the model repository. Cells left
blank by annotators or marked ``no majority'' were likewise completed by the zero-shot
labeler. A provenance flag in the released workbook marks every row, and we emphasize
that the flag does not imply the zero-shot labels were human-audited. Consequently, the
holdout metrics below measure agreement with a mixed human/LLM label distribution, not
with a fully human-annotated benchmark; we return to this in
Section~\ref{sec:limitations}.

\subsection{Why one label is not enough}

The three aspect labels disagree pervasively. A majority of sentences receive
non-identical labels across the three aspects, and in the human-labeled subset the
pairwise rank correlations between aspect labels are close to zero. The class distributions also differ sharply by aspect:
growth labels are comparatively balanced, while employment and inflation labels are
83--85 percent \neu{} (Table~\ref{tab:classdist}). An aggregate model trained on
pooled FOMC sentiment therefore receives its strongest training signal from
growth-related language, which is exactly the behavior we document in aggregate
baselines.

\begin{table}[t]
\centering
\caption{Class distribution of the training workbook by aspect (10{,}500 sentence
rows per aspect).}
\label{tab:classdist}
\begin{tabular}{lrrr}
\toprule
Aspect & \nega{} & \neu{} & \pos{} \\
\midrule
Growth & 1{,}947 & 6{,}281 & 2{,}272 \\
Employment & 602 & 8{,}959 & 939 \\
Inflation & 727 & 8{,}763 & 1{,}010 \\
\bottomrule
\end{tabular}
\end{table}

\section{Method}\label{sec:method}

\subsection{Task formulation}

Let $s$ denote a sentence from FOMC minutes and let
$a \in \mathcal{A} = \{\text{growth}, \text{employment}, \text{inflation}\}$ denote an
aspect. The model estimates
\begin{equation}
p_\theta\bigl(y \mid a, s\bigr), \qquad
y \in \mathcal{Y} = \{\nega, \neu, \pos\},
\label{eq:task}
\end{equation}
the probability distribution over sentiment classes $y$ \emph{given both} the aspect
and the sentence. In words: the model never answers ``what is the sentiment of this
sentence?'' --- it answers ``what is the sentiment of this sentence \emph{for this
aspect}?'' The same sentence $s$ scored under different aspects $a$ may, and often
does, receive different labels. This conditioning is what removes the target ambiguity
of single-output models, where the aspect being measured is fixed implicitly by the
composition of the training data.

\subsection{Encoder and input encoding}

We implement Eq.~\eqref{eq:task} with a single BERT classifier
\citep{devlin2019} initialized from FinBERT-FOMC \citep{gossi2023}. The aspect
enters through BERT's standard sentence-pair interface: the aspect name is the first
segment and the sentence is the second,
\begin{equation}
x = \bigl[\texttt{CLS}\bigr]\; a \;\bigl[\texttt{SEP}\bigr]\; s \;\bigl[\texttt{SEP}\bigr].
\label{eq:input}
\end{equation}
Here $[\texttt{CLS}]$ and $[\texttt{SEP}]$ are BERT's special boundary tokens: the
model reserves the $[\texttt{CLS}]$ position as a summary slot for the whole input, and
$[\texttt{SEP}]$ marks where the aspect ends and the sentence begins. No architecture
change is involved --- the aspect is plain text in the first segment --- so the same
weights serve all three aspects, and a new aspect requires new labeled rows, not a new
head. The encoder maps the token sequence to contextual vectors. We then read off the
final-layer vector at the $[\texttt{CLS}]$ position,
$h_{\texttt{CLS}} \in \mathbb{R}^{d}$ with $d = 768$, and use it as the representation
of the (aspect, sentence) pair.

The classification head is a single linear layer followed by a softmax,
\begin{equation}
p_\theta\bigl(y = c \mid a, s\bigr)
= \frac{\exp\bigl(w_c^\top h_{\texttt{CLS}} + b_c\bigr)}
       {\sum_{c' \in \mathcal{Y}} \exp\bigl(w_{c'}^\top h_{\texttt{CLS}} + b_{c'}\bigr)},
\label{eq:softmax}
\end{equation}
where $w_c$ and $b_c$ are the weight vector and bias for class $c$. The softmax simply
turns the three raw class scores into probabilities that are positive and sum to one;
the predicted label is the class with the largest probability,
$\hat{y} = \arg\max_{c} p_\theta(c \mid a, s)$.

\subsection{Class-weighted training objective}

Table~\ref{tab:classdist} shows severe class imbalance: for employment and inflation,
83--85 percent of labels are \neu{}. A model trained on the plain cross-entropy
loss could reach high accuracy by over-predicting \neu{} while learning little about
the minority classes that carry most of the economic signal. We therefore minimize a
class-weighted cross-entropy,
\begin{equation}
\mathcal{L}(\theta)
= -\,\frac{\sum_{i=1}^{N} w_{y_i} \,
\log p_\theta\bigl(y_i \mid a_i, s_i\bigr)}{\sum_{i=1}^{N} w_{y_i}},
\qquad
w_c = \frac{N}{K \cdot N_c},
\label{eq:loss}
\end{equation}
where $N$ is the number of training examples, $K = 3$ is the number of classes, and
$N_c$ is the number of training examples with label $c$. The weight $w_c$ is inversely
proportional to class frequency: a mistake on a rare \nega{} example costs the model
more than a mistake on a common \neu{} example, by exactly the factor needed so that
each class contributes equally to the loss in expectation. The denominator is the
weighted mean used by standard implementations of weighted cross-entropy, so the
weighting rebalances the gradient without changing the overall scale of the loss.

\subsection{Evaluation metrics}

Accuracy alone is uninformative under this imbalance, so we report macro-averaged
precision, recall, and F1. For each class $c$, precision $P_c$ is the share of
predicted-$c$ examples that are truly $c$, recall $R_c$ is the share of true-$c$
examples that the model finds, and
\begin{equation}
F1_c = \frac{2 P_c R_c}{P_c + R_c},
\qquad
\text{macro-}F1 = \frac{1}{K} \sum_{c \in \mathcal{Y}} F1_c .
\label{eq:f1}
\end{equation}
The macro average weights all classes equally regardless of frequency, so a model that
ignores the rare classes is penalized even if its accuracy looks high.

Because the three classes are ordered (\nega{} $<$ \neu{} $<$ \pos{}), we additionally
report distance-sensitive errors. Mapping class ids to shifted ordinal scores
$\tilde{y} = y + 1 \in \{1, 2, 3\}$,
\begin{equation}
\mathrm{MAE} = \frac{1}{N}\sum_{i=1}^{N}
\bigl|\hat{\tilde{y}}_i - \tilde{y}_i\bigr|,
\qquad
\mathrm{MSE} = \frac{1}{N}\sum_{i=1}^{N}
\bigl(\hat{\tilde{y}}_i - \tilde{y}_i\bigr)^2 .
\label{eq:mae}
\end{equation}
These treat a \nega{}-for-\pos{} confusion (distance 2) as worse than a
\nega{}-for-\neu{} confusion (distance 1), which the classification metrics in
Eq.~\eqref{eq:f1} cannot distinguish. The shift to $\{1,2,3\}$ exists only so that
percentage-type errors are well defined away from zero; it does not affect MAE or MSE
orderings.

\subsection{From sentence scores to a monthly aspect index}

For time-series use, sentence-level predictions are aggregated per document (or per
month) into a net-balance index. Let $S_t$ be the set of scored sentences in period
$t$. The index for aspect $a$ is
\begin{equation}
I_a(t) = \frac{1}{|S_t|} \sum_{s \in S_t}
\Bigl( \mathbf{1}\bigl[\hat{y}(a,s) = \pos\bigr]
     - \mathbf{1}\bigl[\hat{y}(a,s) = \nega\bigr] \Bigr),
\label{eq:index}
\end{equation}
where $\mathbf{1}[\cdot]$ is the indicator function (one if the condition holds, zero
otherwise). The index is the share of positive sentences minus the share of negative
sentences for that aspect, bounded in $[-1, 1]$: $+1$ would mean every sentence signals
the aspect moving up, $-1$ that every sentence signals it moving down, and values near
zero indicate balanced or predominantly neutral language.

\subsection{Dilemma sentences}

The aspect-conditioned design makes policy tension directly observable at the sentence
level. We call $s$ a \emph{real-activity-versus-inflation dilemma sentence} when its
real-activity reading and its inflation reading are non-neutral with opposite policy
implications:
\begin{equation}
\Bigl( \hat{y}(\text{growth}, s) = \pos
\;\lor\; \hat{y}(\text{employment}, s) = \pos \Bigr)
\;\land\;
\hat{y}(\text{inflation}, s) = \pos .
\label{eq:dilemma}
\end{equation}
In words: the sentence reports real activity improving \emph{and} inflation moving up
--- good news on one side of the dual mandate that is simultaneously tightening
pressure on the other. These are precisely the sentences on which a single aggregate
label is least interpretable, because any one polarity must discard one of the two
readings.

\section{Training Setup}\label{sec:training}

We fine-tune for 4 epochs with learning rate $2 \times 10^{-5}$, batch size 16,
weight decay 0.01, warmup ratio 0.1, maximum sequence length 256, and the class
weights of Eq.~\eqref{eq:loss}, on a single Tesla T4 GPU with seed 42.

The split is designed to prevent leakage. Because each sentence appears three times in
the stacked data (once per aspect), a naive random split over the 31{,}500 rows would
place the same sentence in both train and eval under different aspects, letting the
model score eval rows partly by memorizing sentences. We instead split \emph{grouped by
exact source sentence}: 10 percent of the 9{,}581 unique sentences (959 sentences,
which account for 1{,}041 workbook rows including oversampled duplicates, hence
$1{,}041 \times 3 = 3{,}123$ eval rows) form the
holdout, and no sentence appears in both splits. A row-level split manifest is released
with the model so the split can be audited and reproduced exactly.

\section{Results}\label{sec:results}

\subsection{Holdout performance}

Table~\ref{tab:overall} reports holdout results overall and by aspect. The model
reaches 0.879 accuracy and 0.798 macro F1 across the three aspects pooled. Performance
is strongest on inflation (macro F1 0.810) and growth (0.790), and weakest on
employment (0.739), where the \nega{} class has only 56 holdout examples.

\begin{table}[t]
\centering
\caption{Holdout performance (3{,}123 rows; sentence-grouped split, seed 42).
MAE and MSE use the shifted ordinal scores of Eq.~\eqref{eq:mae}.}
\label{tab:overall}
\begin{tabular}{lrrrrr}
\toprule
 & Accuracy & Macro F1 & Macro P & Macro R & MAE \\
\midrule
All aspects & 0.879 & 0.798 & 0.771 & 0.832 & 0.140 \\
\midrule
Growth & 0.808 & 0.790 & 0.769 & 0.821 & 0.210 \\
Employment & 0.906 & 0.739 & 0.711 & 0.775 & 0.110 \\
Inflation & 0.923 & 0.810 & 0.797 & 0.835 & 0.099 \\
\bottomrule
\end{tabular}
\end{table}

\begin{table}[t]
\centering
\caption{Per-class holdout performance, all aspects pooled.}
\label{tab:perclass}
\begin{tabular}{lrrrr}
\toprule
Class & Precision & Recall & F1 & Support \\
\midrule
\nega{} & 0.666 & 0.778 & 0.718 & 325 \\
\neu{} & 0.958 & 0.905 & 0.931 & 2{,}369 \\
\pos{} & 0.688 & 0.814 & 0.746 & 429 \\
\bottomrule
\end{tabular}
\end{table}

Two caveats matter more than the headline numbers. First, the
per-class breakdown (Table~\ref{tab:perclass}) shows the pattern expected under class
imbalance:
\neu{} is easy (F1 0.931), while the economically informative minority classes are
harder (\nega{} 0.718, \pos{} 0.746). Recall exceeds precision for both minority
classes, which is the intended effect of the class weights in Eq.~\eqref{eq:loss}: the
model is tuned to find directional sentences at the cost of some false alarms. Second,
the aspect ranking partly reflects base rates (employment accuracy of 0.906 is less
impressive than it looks, since 85 percent of employment labels are \neu{}), which is
exactly why we report macro F1 per aspect rather than accuracy alone.

The confusion structure is consistent with the ordinal reading: most errors are
one-step confusions with \neu{}, and direct \nega{}/\pos{} swaps are rare (59 of
3{,}123 rows). Full confusion matrices, per aspect, ship with the model as a JSON
artifact.

\subsection{Comparison with aggregate sentiment models}

We score the human-labeled benchmark sentences with three widely used single-output
models: FinBERT-FOMC \citep{gossi2023}, FinBERT-Prosus \citep{araci2019}, and
VADER \citep{hutto2014}. Evaluated against each aspect's human labels in turn, all
three models align best with growth labels and collapse against inflation labels, with
inflation-aligned macro F1 of 0.249, 0.183, and 0.239, respectively --- less than half
of their growth-aligned scores. The pattern supports the central claim: aggregate FOMC
sentiment models are, in effect, growth models. They are not making random mistakes on
inflation; they are answering a different question than the inflation analyst is
asking.

\section{Application: 2025--2026 FOMC Minutes}\label{sec:application}

We apply the model to 2{,}149 sentences from the ten FOMC minutes released between
January 2025 and March 2026, scoring each sentence under all three aspects and
aggregating by Eq.~\eqref{eq:index}.

Three findings stand out. First, the growth and inflation indices move apart over the
sample: stretches of minutes in which real-activity language improves while
inflation language stays elevated produce visibly diverging aspect indices, a
separation that no single aggregate series can display. Second, the dilemma filter of
Eq.~\eqref{eq:dilemma} isolates 45 real-activity-versus-inflation dilemma sentences:
the sentences where committee language simultaneously reports improving activity
and rising price pressure. These sentences cluster in meetings where the policy
discussion itself records tension between the two mandate sides, and they are the
natural reading list for an analyst who wants the dilemma passages without reading
every page. Third, the inflation aspect index correlates at 0.361 with the Cleveland
Fed inflation-expectations measure over the overlapping sample, while the three
aggregate models correlate at $-0.134$, 0.039, and 0.058. An aspect-conditioned
inflation score, read from the same minutes with the same encoder family, carries
information about inflation expectations that aggregate sentiment misses.

\section{Limitations}\label{sec:limitations}

Four limitations bound the scope of these claims. First, 87 percent of training labels are zero-shot
LLM labels; the holdout metrics therefore measure agreement with a mixed human/LLM
label distribution. The provenance flags make this auditable, and re-evaluation
against a fully human-labeled benchmark is the natural next step, but the headline
metrics should not be read as human-agreement rates. Second, the three-class ordinal
scale compresses intensity: ``edged up'' and ``surged'' both map to \pos{}. Third, the
model is trained on FOMC minutes and is not a general financial sentiment model;
transfer to speeches, statements, or other central banks is untested. Fourth, the
aspect set is fixed at three; the conditioned-input design makes extension cheap in
principle (financial stability, fiscal policy), but each extension requires new labeled
data.

\section{Conclusion}

Single-output sentiment models applied to FOMC minutes mainly measure growth, because
growth language dominates the corpora they are trained on. We reformulated FOMC
sentiment measurement as aspect-conditioned classification, trained a single model
that scores growth, employment, and inflation separately, and released it with its
training data, split manifest, and full evaluation artifacts. On a leakage-guarded
holdout the model reaches 0.798 macro F1, and on 2025--2026 minutes it separates the
two sides of the dual mandate, isolates the dilemma sentences where aggregate labels
fail, and tracks inflation expectations better than aggregate baselines. The broader
point is methodological: for policy text, the question ``sentiment about what?''
belongs in the model input, not in the analyst's assumptions.

\section*{Reproducibility}

The model, tokenizer, training workbook with row-level label provenance, zero-shot
labeling prompt, training script, split manifest, metric history, and detailed
evaluation artifacts (per-aspect and per-class metrics with confusion matrices) are
available at \url{https://huggingface.co/Wonseong/FinBERT-FOMC-aspects}.

\bibliographystyle{plainnat}
\bibliography{references}

\end{document}